\documentclass[conference]{IEEEtran}
\IEEEoverridecommandlockouts

\usepackage{cite}
\usepackage{amsmath,amssymb,amsfonts}
\usepackage{graphicx}
\usepackage{textcomp}
\usepackage{xcolor}
\usepackage{array}
\usepackage{adjustbox}
\usepackage{stfloats}
\usepackage{comment}
\usepackage{balance}
\usepackage{placeins}
\usepackage{url}

\begin{document}

\title{EvoFFT: Evolutionary Multi-Objective Design Space Exploration of Mixed-Precision FFT Architectures for RISC-V Systems}

\author{
\IEEEauthorblockN{Shaivi Nandi\textsuperscript{*}\thanks{\textsuperscript{*}Shaivi Nandi and H. Rohan Kamath contributed equally to this work.}}
\IEEEauthorblockA{\textit{IIIT Bangalore}\\
Bengaluru, India}
\and
\IEEEauthorblockN{H. Rohan Kamath\textsuperscript{*}}
\IEEEauthorblockA{\textit{IIIT Bangalore}\\
Bengaluru, India}
\and
\IEEEauthorblockN{Madhav Rao}
\IEEEauthorblockA{\textit{IIIT Bangalore}\\
Bengaluru, India}
}

\maketitle

\begin{abstract}
As edge-computing demands increasingly dense on-chip digital signal processing (DSP) acceleration, navigating the trade-offs among precision, power dissipation, silicon area, and latency presents a massive design space intractable for manual optimization. This paper presents \textit{EvoFFT}, an automated system-level design space exploration (DSE) framework for mixed-precision Fast Fourier Transform (FFT) processors using the NSGA-II algorithm. We have developed a closed-loop pipeline comprising a parameterized hardware template compiler, an Icarus Verilog simulation wrapper for Signal-to-Quantization-Noise Ratio (SQNR) evaluation, and a dual physical synthesis chain (Yosys+OpenROAD and Xilinx Vivado) for precise area, power, and timing extraction. The template dynamically explores multi-stage precision scaling between FP4 (E2M1) and FP8 (E4M3) formats. Driven by multi-objective cost functions, \textit{EvoFFT} autonomously converges upon a non-dominated front over the evaluated space of optimized cores across transform lengths. Its efficacy is shown by integrating a 256-point Pareto-optimal core into a RISC-V SoC. This work shifts from static design to automated hardware-software co-synthesis.
\end{abstract}


\section{Introduction}
The Fast Fourier Transform (FFT) is vital for Digital Signal Processing (DSP) in applications like telecommunications and radar. As these tasks migrate to resource-constrained edge devices, strict power and silicon budgets demand highly optimized hardware. While reduced-precision arithmetic reduces power, area, and latency, uniformly applying it severely degrades algorithmic fidelity, as measured by Signal-to-Quantization-Noise Ratio (SQNR).
Mixed-precision architectures such as combining 8-bit FP8 (E4M3) and 4-bit FP4 (E2M1) offer granular control over the Power-Area-Accuracy-Latency trade-off. However, independently assigning precisions to adders and multipliers in an $N$-point radix-2 FFT creates a massive $4^{\log_2 N}$ design space. Existing methods, including static libraries and standard Reinforcement Learning (RL), fall short. RL struggles with slow physical synthesis iterations, delayed rewards, and the inability to capture true multi-objective Pareto frontiers by collapsing constraints into a single scalar.

To overcome these limitations, we introduce \textit{EvoFFT}, an automated, closed-loop Design Space Exploration (DSE) framework that co-synthesizes hardware and software to map the optimal limits of mixed-precision FFTs.
The primary contributions of this paper are:
    i) \textbf{Generative RTL and Verification:} Synthesizable mixed-precision Verilog datapaths with concurrent memory routing, verified via cycle-accurate SQNR benchmarking against FP32/FP64 models.
    ii) \textbf{Dual-Target Physical Synthesis:} In-the-loop metric extraction via an open-source ASIC flow (45\,nm via Yosys/OpenROAD) and an FPGA flow (Xilinx Vivado).
    iii) \textbf{Multi-Objective Evolutionary Search:} NSGA-II exploration mapping non-dominated trade-off fronts over the evaluated space for transform lengths $N=2$ to $1024$.

\section{Background}

\textbf{Floating Point Formats:}
The framework explores sub-byte arithmetic using two compact formats, supported by dedicated hardware shifters and rounding logic.
i) \textbf{FP8 (E4M3):} 1 sign, 4 exponent, 3 mantissa bits. Serves as a high-precision baseline.
ii) \textbf{FP4 (E2M1):} 1 sign, 2 exponent, 1 mantissa bit. Provides aggressive area and power savings.

\textbf{The FFT Algorithm and Error Propagation:}
The Radix-2 Decimation-in-Time (DIT) FFT reduces the $\mathcal{O}(N^2)$ complexity of the Discrete Fourier Transform to $\mathcal{O}(N \log_2 N)$ by recursively computing $X[k] = X_{even}[k] + W_N^k X_{odd}[k]$ and $X[k + N/2] = X_{even}[k] - W_N^k X_{odd}[k]$ with twiddle factor $W_N^k = e^{-j2\pi k/N}$. Crucially, while standard theory suggests errors in early stages propagate most widely, the small dynamic range of time-domain inputs and the presence of trivial twiddle factors ($W_N^0$) in initial stages make them highly resilient to aggressive quantization. This asymmetry drives our automated search to discover non-intuitive, heterogeneous precision allocations such as deploying FP4 for initial stages to save power, while preserving FP8 for complex intermediate rotations.

\textbf{The NSGA-II Algorithm:}
We utilize NSGA-II to concurrently minimize energy per transform ($\tilde E_{trans}$), quantization susceptibility ($\tilde S$), and latency ($\tilde L$) subject to hard area constraints. A $2\log_2(N)$-bit chromosome $\mathbf{C} = [m_0, a_0, \ldots, m_{S-1}, a_{S-1}]$ encodes multiplier ($m_s$) and adder ($a_s$) precisions across stages, where $m_s, a_s \in \{0, 1\}$. Non-dominated sorting and crowding-distance selection preserve Pareto diversity across generations, applying stage-aware crossover and mutation operators to thoroughly explore sparse regions of the trade-off space without collapsing competing objectives into an arbitrary scalar.

\section{The EvoFFT Design Space Exploration Framework}
\begin{figure}[!ht]
    \centering
    \vspace{-4mm}
    \includegraphics[width=1.0\linewidth]{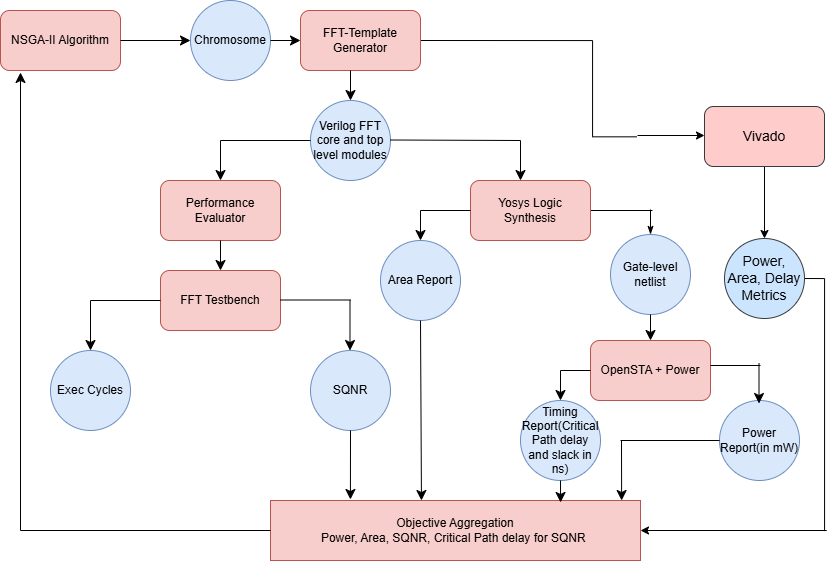}
    \vspace{-4mm}
    \caption{Flowchart of the pipeline built.}
    \label{fig:pipeline}
    \vspace{-4mm}
\end{figure}

Rather than relying on static structural designs, \textit{EvoFFT} treats multi-stage micro-floating-point allocation as a multi-objective optimization problem. As illustrated in Fig.~\ref{fig:pipeline}, the engine orchestrates a generative hardware compiler, a cycle-accurate functional evaluator, and a multi-tool physical synthesis layer.
We evaluate radix-2 Decimation-in-Time (DIT) architectures for transform sizes $N = 2$ to $1024$. The discrete design space is mapped by a chromosome vector $\mathbf{C}$ of length $2\log_2(N)$:
\begin{equation}
\mathbf{C} = \Big[ \big(M_1, A_1\big), \big(M_2, A_2\big), \dots, \big(M_{\log_2 N}, A_{\log_2 N}\big) \Big]
\end{equation}
where $M_s, A_s \in \{0, 1\}$ map the complex multipliers and adders in stage $s$ to either an 8-bit FP8 (E4M3) or a highly truncated 4-bit FP4 (E2M1) format. 

\textbf{Unified Memory and Dual-Target Mapping:} To minimize structural stalling during precision shifts, the compiler meta-programs a unified memory using behavioral arrays that pack 16 bits of live data alongside an 8-bit shadow in the alternate format. This enables zero-latency ping-pong read/write bank swaps without requiring specialized mixed-memory macros. For ASIC targets, this maps natively to instantiated OpenRAM-generated true dual-port $512 \times 24$ SRAM macros. This prevents the register-inference explosion and obscured power/area metrics that occur when synthesizing multi-kilobit storage with standard-cell libraries.

\textbf{Datapath Components and FSM:} A bit-reversal module reorders input vectors at load time to eliminate separate routing passes, and a parameterized Address Generation Unit (AGU) halves twiddle ROM storage. The core arithmetic is executed via one shared combinational butterfly (having zero internal pipeline latency) containing both the FP4 and FP8 multiply and add chains. The chromosome simply selects which result propagates. Crucially, operand isolation via logic gating ANDs the unselected cone's operands to zero, reducing toggle activity by up to 61.6\% depending on the active precision stage. Resolved at elaboration via Verilog \texttt{generate} blocks, all operators adhere to subnormal normalization and round-to-nearest-even logic. A 4-state synchronous FSM (IDLE, RUN, FLUSH, DONE) orchestrates the streaming execution through this datapath, utilizing a 12-cycle inter-stage stall to safely manage memory transitions.

\textbf{Performance Evaluator:} Algorithmic stability is verified by simulating the compiled RTL via Icarus Verilog against 11 severe spectral signal profiles (e.g., LFM Chirps, Doppler Bursts). Degradation is measured against an FP64 reference model using the Signal-to-Quantization-Noise Ratio, $\text{SQNR} = 10\log_{10} \left( \sum |X_{\text{golden}}|^2 \,/\, \sum |X_{\text{golden}} - X_{\text{approx}}|^2 \right)$.

\textbf{Optimization Strategy and Fitness Formulation:} NSGA-II navigates the space to minimize $\min_{\mathbf{C}} \mathbf{f}(\mathbf{C}) = [\tilde E_{trans}, \tilde S, \tilde L]$ subject to a hard area constraint, balancing energy per transform ($\tilde E_{trans}$), normalized latency ($\tilde L$), and functional susceptibility $\tilde S = (\max(0, 50 - \text{SQNR})/50)^2$ (a hinge penalty that avoids penalizing excessive accuracy). Physical metrics are extracted in-the-loop via an open-source ASIC flow (Yosys + OpenROAD) and batch-mode Xilinx Vivado TCL scripts, with evolutionary crossover strictly enforced at stage boundaries.

\section{Framework Performance and Computational Evaluation}

Across transform sizes scaling from $N=2$ to $1024$, the mixed-precision search space spans $\sum_{k=1}^{10} 4^k \approx 1.4\times 10^6$ configurations. To prevent premature convergence across high-dimensional trade-offs, the NSGA-II engine evaluates a 30-chromosome population per transform length with a 0.9 stage-aware crossover and 0.05 adaptive mutation probability. By coupling the evolutionary search with a deduplicating hash cache to avoid redundant synthesis runs, \textit{EvoFFT} converged on the non-dominated Pareto front across all transform sizes by evaluating exactly 4,227 unique topologies, achieving a 99.7\% reduction in downstream CAD synthesis overhead relative to exhaustive search. Executed across 8 asynchronous worker threads, the search converged across all sizes in approximately 25 hours (averaging 82 seconds per candidate at $N=256$). Closed-loop cycle-accurate simulations simultaneously verified functional stability across 11 spectral stress profiles, enforcing exact execution bounds spanning 18 cycles for $N=2$, 57 cycles for $N=8$, and 5,263 cycles for $N=1024$ on the ASIC datapath (and 16, 51, and 5,243 cycles on the FPGA datapath).

\textbf{System-Level RISC-V Integration and Algorithmic Verification:}
To validate the end-to-end co-design, a synthesized mixed-precision FFT core was integrated into a RISC-V SoC via the PicoRV32 Co-Processor Interface (PCPI). Using custom R-type instructions (\texttt{FFTLOAD}, \texttt{FFTSTORE}, \texttt{FFTSTART}, \texttt{FFTWAIT}), SoC simulations confirmed that CPU orchestration matched standalone cycle-accurate evaluations within 1.2\% (1,109 vs 1,123 cycles for the bare datapath). Specifically, processing a 256-point frame occupied 4,187 cycles for the accelerator (including PCPI interface transfers) and 17,028 cycles end-to-end. At the FPGA post-route closing frequency of 29.43 MHz, this yields 1,728 end-to-end transforms per second.

\section{DSE Trends, Pareto Analysis, and Benchmarking}

\textbf{The Sub-Byte Quantitative Exploration Gap:}
Prior DSE literature operates almost exclusively within uniform fixed-point or standard IEEE 754 floating-point formats (FP32/FP64), largely avoiding the non-linear boundaries of sub-byte arithmetic. While approximate computing has tuned mantissa bit-widths within legacy formats, sub-byte mixed precision remains unaddressed. The closest algorithmic proxy, Deveshwar et al.~\cite{deveshwar2026}, explored software-simulated MXFP8 microscaling without physical hardware realization. \textit{EvoFFT} is the first to close the DSE loop by generating, physically synthesizing, and routing multi-stage mixed FP4/FP8 radix-2 DIT FFT architectures on-silicon, capturing true post-implementation trade-offs.

\textbf{Algorithmic Optimization Framework Benchmarking:}
The structural advantage of our automated paradigm is evident when compared to manual approximations. While Yan et al.~\cite{yan2023} achieve 40\% LUT savings for a 256-point pipeline by adjusting mantissas on an FP32 baseline, our NSGA-II engine explores a multi-stage micro-floating-point domain to concurrently optimize power, area, SQNR, and delay.

Similarly, Wen et al.~\cite{wen2023} report a 52\% Area-Delay-Product (ADP) improvement and 23\% energy mitigation. Our framework extends this exploration by searching down to 4-bit boundaries, unlocking up to 77\% logic cell preservation relative to standard FP32 baselines, and 55\% against FP16 architectures at $N=256$ post-route on FPGA. 

Crucially, while the proposed $N=256$ mixed-precision core exhibits a slightly lower absolute throughput compared to a uniform FP16 architecture ($0.83\times$), it natively outperforms standard FP32 designs ($1.12\times$). When normalized for area efficiency, the framework's advantage becomes highly pronounced: the optimized core achieves a $1.83\times$ and $4.90\times$ improvement in throughput per 1,000 LUTs against the FP16 and FP32 baselines, respectively.

On the ASIC flow, we compare the selected mixed-precision cores against uniform FP16 and FP32 implementations of the same architecture, all taken through the same 45~nm post-route flow at a 10~ns constraint. The post-route core is $0.524$~mm$^2$, which is $1.13\times$ and $1.70\times$ smaller than FP16 ($0.594$~mm$^2$) and FP32 ($0.889$~mm$^2$). The mixed core is also more energy-efficient: energy per transform is $1.12$-$1.48\times$ lower than FP16 and $2.10$-$2.75\times$ lower than FP32 across $N=2$-$1024$ (e.g., $425.8$ vs.\ $480.6$ and $894.5$~nJ at $N=1024$). The throughput cost is size-dependent: compute-only throughput lies between $0.74\times$ and $1.20\times$ of FP16, and between $0.74\times$ and $1.21\times$ of FP32. Through the PicoRV32 SoC, end-to-end throughput is $0.93$-$1.58\times$ that of FP32 and $0.69$-$1.05\times$ that of FP16. Per watt, end-to-end efficiency is $1.99$-$3.88\times$ better than FP32 and $0.79$-$1.29\times$ relative to FP16, so the clearest advantage is against FP32, while against FP16 the gains are modest and not uniform across $N$. Power is SAIF-measured, but the activity files annotate only $0.14$-$0.40\%$ of nets, so absolute power (and therefore the energy ratios) carries that uncertainty. Baseline SQNR was not available for these designs, so the accuracy cost relative to FP16/FP32 is not quantified here.

For large-scale processing, Zhang et al.~\cite{zhang2025} achieve a 0.42 mm$^2$ standard-cell area in 40 nm CMOS using block floating-point approximation. In comparison, our generated cores yield competitive power bounds ($N=8$ to $1024$) and demonstrate synthesis flexibility across fabrication targets.

\textbf{Cross-Architecture Scaling Trends:}
The power of the \textit{EvoFFT} tool lies in its ability to map macroscopic trends across pipeline depths that differ entirely between FPGA and ASIC flows. For FPGA, as $N$ increases from 2 to 1024, the framework's folded architecture maintains a flat scaling profile, similar to standard FP16 and FP32 baseline implementations. However, the mixed-precision advantage manifests as a massive structural level shift: achieving a 2.2$\times$ to 4.4$\times$ area reduction over uniform baselines. Area (LUTs) scales minimally, corresponding strictly to the $\log_2(N)$ pipeline reconfiguration depth. Meanwhile, the maximum achievable SQNR gracefully degrades due to cumulative quantization noise. Measured post-route closing periods confirm physical viability, ranging from 20.4 ns at $N=2$ up to 34.2 ns at $N=1024$.

Furthermore, Table~\ref{tab:fpga_results_full} details the specific chromosome configurations and corresponding physical metrics for the optimized baseline across all transform sizes on the target FPGA (xc7a35tcpg236-1). Absolute throughput (expressed in transforms per second) is derived analytically by dividing the measured post-route closing frequency by the exact number of execution clock cycles per transform. LUTs, power, period and throughput are post-route; LUTRAM, FF, BRAM and DSP48E1 counts are post-synthesis. To evaluate structural efficiency across differing pipeline capacities, this absolute throughput is normalized by the layout area to report kilo-transforms per second per 1,000 LUTs (kTPS/1kLUT). 

\begin{table}[t]
\centering
\caption{Optimized Mixed-Precision Architectures by FFT Size ($N$) on FPGA (xc7a35tcpg236-1).}
\label{tab:fpga_results_full}
\setlength{\tabcolsep}{2pt}
\begin{adjustbox}{max width=\columnwidth}
\renewcommand{\arraystretch}{0.78}
\begin{tabular}{|c|l|c|c|c|c|c|c|c|c|c|c|r|r|}
\hline
\textbf{$N$} &
\textbf{FFT Configuration} &
\textbf{\begin{tabular}[c]{@{}c@{}}Area\\ (LUTs)\end{tabular}} &
\textbf{\begin{tabular}[c]{@{}c@{}}LUT-\\ RAM\end{tabular}} &
\textbf{FF} &
\textbf{BRAM} &
\textbf{DSP} &
\textbf{\begin{tabular}[c]{@{}c@{}}Power\\ (mW)\end{tabular}} &
\textbf{\begin{tabular}[c]{@{}c@{}}Energy\\ (nJ)\end{tabular}} &
\textbf{\begin{tabular}[c]{@{}c@{}}SQNR\\ (dB)\end{tabular}} &
\textbf{\begin{tabular}[c]{@{}c@{}}Period\\ (ns)\end{tabular}} &
\textbf{Cycles} &
\textbf{\begin{tabular}[c]{@{}c@{}}E2E Tput\\ (trans/s)\end{tabular}} &
\textbf{\begin{tabular}[c]{@{}c@{}}Tput/Area\\ (kTPS/1kLUT)\end{tabular}} \\
\hline\hline
2    & \texttt{01}                   & 786  & 39 & 228 & 0 & 4  & 7.0  & 1.12    & 41.48 & 20.42 & 16   & 1,958,864 & 3,894.1 \\ \hline
4    & \texttt{0100}                 & 874  & 43 & 112 & 4 & 6  & 24.0 & 7.44    & 74.22 & 23.26 & 31   &   895,672 & 1,586.8 \\ \hline
8    & \texttt{000001}               & 934  & 46 & 119 & 4 & 6  & 23.0 & 11.73   & 25.91 & 23.88 & 51   &   498,524 &   879.1 \\ \hline
16   & \texttt{10101111}             & 1510 & 69 & 140 & 4 & 10 & 37.0 & 30.71   & 23.64 & 32.90 & 83   &   205,373 &   242.5 \\ \hline
32   & \texttt{0000111111}           & 1407 & 73 & 149 & 4 & 10 & 39.0 & 55.77   & 23.92 & 33.90 & 143  &   108,450 &   146.6 \\ \hline
64   & \texttt{000011111111}         & 1472 & 74 & 150 & 4 & 10 & 43.0 & 114.81  & 23.49 & 33.60 & 267  &    56,798 &    75.7 \\ \hline
128  & \texttt{00001111111111}       & 1468 & 77 & 157 & 4 & 10 & 43.0 & 230.05  & 23.19 & 34.17 & 535  &    27,925 &    37.3 \\ \hline
256  & \texttt{0000111111111111}     & 1553 & 78 & 158 & 4 & 10 & 46.0 & 516.58  & 23.17 & 33.98 & 1123 &    13,701 &    16.9 \\ \hline
512  & \texttt{000011111111111100}   & 1517 & 80 & 163 & 4 & 10 & 30.0 & 724.50  & 17.29 & 33.35 & 2415 &     6,717 &     8.2 \\ \hline
1024 & \texttt{00001111111111110000} & 1632 & 82 & 166 & 4 & 10 & 31.0 & 1625.33 & 16.80 & 34.17 & 5243 &     3,133 &     3.4 \\ \hline
\end{tabular}
\end{adjustbox}
\end{table}

Similar to the FPGA trends, the ASIC flow (Table~\ref{tab:asic_results}) exhibits a stable power profile across all transform sizes ($6.96$-$8.21$~mW total). The post-route core area is identical for every size ($0.523502$~mm$^2$) because area and power are dominated by the memory instantiation rather than by $N$: the design always instantiates four OpenRAM $512\times24$ SRAM macros (two ping-pong banks of two sub-banks each), regardless of the transform length, with all macro ports enabled in every cycle, and the fixed floorplan is set by these macros. In addition, a single shared mixed-precision butterfly and a fixed 10~ns clock are reused at every $N$, so the logic area, critical path and per-cycle switching activity barely change; a larger transform only widens the address and stage counters. Post-route critical paths stay within $9.91$-$10.73$~ns, so every selected design meets the 10~ns constraint with non-negative slack ($0.03$--$0.65$~ns). Energy per transform therefore grows through the cycle count rather than through power. Power in Table~\ref{tab:asic_results} is total post-route power, while energy is computed from dynamic power $\times$ cycles $\times$ 10\,ns.

\begin{table}[t]
\centering
\caption{Optimized Mixed-Precision Architectures by FFT Size ($N$) on ASIC (45\,nm, Core Area = $0.524\,\text{mm}^2$)}
\vspace{-2mm}
\label{tab:asic_results}
\setlength{\tabcolsep}{2.5pt}
\begin{adjustbox}{max width=\columnwidth}
\renewcommand{\arraystretch}{0.82}
\begin{tabular}{|c|l|c|c|c|c|c|r|r|}
\hline
\textbf{$N$} &
\textbf{FFT Configuration} &
\textbf{\begin{tabular}[c]{@{}c@{}}Power\\ (mW)\end{tabular}} &
\textbf{\begin{tabular}[c]{@{}c@{}}Energy\\ (nJ)\end{tabular}} &
\textbf{\begin{tabular}[c]{@{}c@{}}SQNR\\ (dB)\end{tabular}} &
\textbf{\begin{tabular}[c]{@{}c@{}}Delay\\ (ns)\end{tabular}} &
\textbf{Cycles} &
\textbf{\begin{tabular}[c]{@{}c@{}}E2E Tput\\ (trans/s)\end{tabular}} &
\textbf{\begin{tabular}[c]{@{}c@{}}Throughput / Area\\ (trans/s/mm$^2$)\end{tabular}} \\
\hline\hline
2    & \texttt{10}                 & 7.47 & 1.33   & 100.00 & 10.66 & 18   & 499,700 & 954,533 \\ \hline
4    & \texttt{0101}               & 6.96 & 2.42   & 21.48  & 10.73 & 35   & 283,505 & 541,555 \\ \hline
8    & \texttt{110111}             & 7.93 & 4.49   & 22.10  & 10.10 & 57   & 165,367 & 315,885 \\ \hline
16   & \texttt{11011101}           & 7.52 & 6.79   & 18.93  & 10.14 & 91   &  87,372 & 166,899 \\ \hline
32   & \texttt{1111010101}         & 7.47 & 11.35  & 17.40  &  9.91 & 153  &  46,230 &  88,310 \\ \hline
64   & \texttt{111111011111}       & 7.09 & 19.61  & 21.10  & 10.14 & 279  &  22,974 &  43,884 \\ \hline
128  & \texttt{11111110111111}     & 7.19 & 39.20  & 19.76  & 10.26 & 549  &  11,425 &  21,825 \\ \hline
256  & \texttt{1001111110101000}   & 8.21 & 92.94  & 27.47  & 10.06 & 1139 &   5,828 &  11,132 \\ \hline
512  & \texttt{100000000100100000} & 7.59 & 183.20 & 26.47  & 10.09 & 2433 &   2,896 &   5,532 \\ \hline
1024 & \texttt{10001111111111101110}& 8.14 & 425.78 & 27.44  & 10.09 & 5263 &   1,441 &   2,752 \\ \hline
\end{tabular}
\end{adjustbox}
\end{table}

\textbf{Intra-Architecture Pareto Analysis:}

\begin{figure}[t]
    \centering
    \includegraphics[
        width=1\columnwidth,
        keepaspectratio
    ]{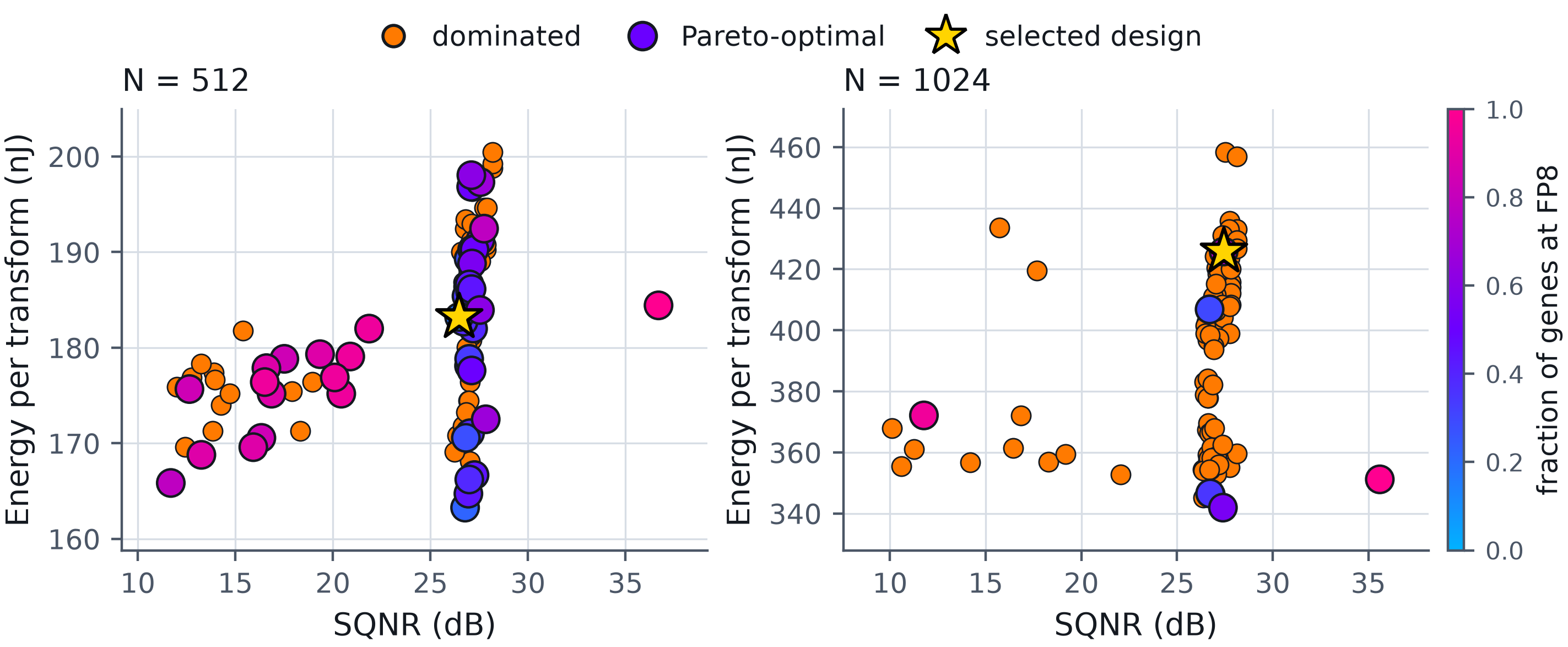}
    \vspace{-3mm}
    \caption{ASIC Pareto projections for (left) $N=512$ and (right) $N=1024$, showing trade-offs between energy per transform and SQNR.}
    \label{fig:asic_pareto}
    \vspace{-3mm}
\end{figure}

The ASIC Pareto fronts in Fig.~\ref{fig:asic_pareto} trade energy against SQNR: $N=1024$ has six non-dominated solutions (342--426\,nJ/FFT, 11.8--35.6\,dB, 10.09--10.52\,ns) and $N=512$ has 43 (163--198\,nJ/FFT, 11.7--36.7\,dB, 9.93--10.66\,ns), at a near-constant area of about $523{,}500\,\mu\text{m}^2$. The FPGA results follow similar trends.

\begin{table}[!t]
\centering
\scriptsize
\renewcommand{\arraystretch}{0.88}
\caption{SOTA comparison at $N=1024$ with normalised area, power and energy (defined in the text).}

\vspace{-2mm}
\label{tab:power_comp}
\setlength{\tabcolsep}{2pt}
\begin{adjustbox}{max width=\columnwidth}
\begin{tabular}{|l|c|c|c|c|c|}
\hline
\textbf{Metric / Feature} & \textbf{Proposed} & \textbf{\cite{xchen2018}} & \textbf{\cite{aspaul2014}} & \multicolumn{2}{c|}{\textbf{\cite{alsuhli2025}$^{*}$}} \\
 & & & & \textbf{(non-pipelined)} & \textbf{(pipelined)} \\ \hline\hline
Technology / Supply Voltage & 45\,nm / 1.0\,V & 45\,nm / 0.9\,V & 45\,nm / 1.08\,V & 45\,nm / 1.0\,V & 45\,nm / 1.0\,V \\ \hline
Clock Frequency & 100\,MHz & 1\,GHz & 100\,MHz & 151\,MHz & 453\,MHz \\ \hline
Range of FFT Size Covered & 2--1024 & 2--$2^{20}$ & 32--2048 & 4--1024 & 4--1024 \\ \hline
Data Type (word per real value) & \begin{tabular}[c]{@{}c@{}}FP4/FP8\\mixed (8-bit)\end{tabular} & \begin{tabular}[c]{@{}c@{}}FP32\\(32-bit)\end{tabular} & \begin{tabular}[c]{@{}c@{}}FP32\\(32-bit)\end{tabular} & \begin{tabular}[c]{@{}c@{}}FP64\\(64-bit)\end{tabular} & \begin{tabular}[c]{@{}c@{}}FP64\\(64-bit)\end{tabular} \\ \hline
Area Footprint (mm$^2$) & 0.524 & 2.4 & 0.973 & 0.705 & 0.705 \\ \hline
Power Dissipation (mW) & 8.14 & 91.3 & 68.17 & 81.5 & 181.8 \\ \hline
Execution Time ($\mu$s) & 52.63 & 1.38 & 206.44 & 15.24 & 5.10 \\ \hline
Normalised Area $\hat{A}$ (mm$^2$) & 0.978 & 1.12 & 0.454 & 0.165 & 0.165 \\ \hline
Normalised Power $\hat{P}$ (mW) & 33.0 & 114.1 & 59.2 & 41.3 & 92.0 \\ \hline
Normalised Energy $\hat{E}$ ($\mu$J) & 1735 & 157 & 12,216 & 629 & 469 \\ \hline
\end{tabular}
\end{adjustbox}
\par\vspace{1mm}{\footnotesize $^{*}$Scaled from 22\,nm/0.72\,V to 45\,nm/1.0\,V using \cite{stillmaker2017} (20\,nm coefficients used for 22\,nm).}
\vspace{-2mm}
\end{table}

\small
\textbf{Physical Resource and Fidelity Trade-Off Analysis:}
Table~\ref{tab:area_comp} contrasts the structural cell footprint of our automated balanced solutions against recently published uniform-precision hardware implementations. Driven by the stage-aware chromosome vectors, the framework synthesizes a 1024-point configuration utilizing only 1,632 fabric LUTs post-route. This configuration achieves an area reduction of approximately 6.67 times compared to the 16-bit Half-Precision (HFP) pipeline developed by Heo et al.~\cite{heo2025}, and a 2.71 times resource reduction over the custom 11-bit floating-point core designed by Sahu et al.~\cite{sahu2023} at matching $N=256$ capacities.

\begin{table}[!htp]
\centering
\caption{Area Comparisons (FPGA LUT-based designs for specific $N$)}
\vspace{-2mm}
\label{tab:area_comp}
\begin{adjustbox}{max width=1.1\linewidth}
\renewcommand{\arraystretch}{1.2}
\begin{tabular}{|@{}l|l|l|c@{}|}
\hline
\textbf{Work} & \textbf{Format} & \textbf{N} & \textbf{LUTs} \\ \hline
Heo et al.~\cite{heo2025} & HFP (16-bit) & 1024 & 10,891 \\\hline
\textbf{Proposed (Balanced)} & \textbf{Mixed 4/8-bit} & \textbf{1024} & \textbf{1,632} \\\hline
Sahu et al.~\cite{sahu2023} & 11-bit Float & 256 & 4,215 \\\hline
\textbf{Proposed (Balanced)} & \textbf{Mixed 4/8-bit} & \textbf{256} & \textbf{1,553} \\\hline
Niharika et al.~\cite{niharika2022} & 12-bit Cust. & 8 & 3,149 \\\hline
\textbf{Proposed (Balanced)} & \textbf{Mixed 4/8-bit} & \textbf{8} & \textbf{934} \\ \hline
\end{tabular}
\end{adjustbox}
\end{table}

A defining feature of \textit{EvoFFT} is its decoupled, level-shifted power and area footprint (Table~\ref{tab:power_comp}), which avoids the extensive overhead of spatially unrolled parallel pipelines by wrapping a serialized single-butterfly datapath within a 4-state sequential control loop. Furthermore, rather than relying on vendor FP32 DSP primitives, which Parker~\cite{parker2025} notes inflict severe edge overheads, our proposed soft-logic engine bypasses fixed physical layouts to map structural code directly to sub-byte instructions.

For equitable comparison, the 22\,nm results of Alsuhli et al.~\cite{alsuhli2025} were scaled to 45\,nm using the scaling equations of Stillmaker and Baas~\cite{stillmaker2017}. Since that work provides coefficients for 20\,nm but not 22\,nm, the 20\,nm high-performance multi-gate coefficients were used as an approximation. All ASIC measurements of the proposed core are post-route. Our optimized mixed-precision (FP4/FP8) architecture occupies $0.524$\,mm$^2$, a $4.6\times$ area reduction against the FP32 pipeline in~\cite{xchen2018}, $1.9\times$ against~\cite{aspaul2014} and $1.35\times$ against the scaled design of~\cite{alsuhli2025}. By intentionally trading absolute throughput for energy efficiency, \textit{EvoFFT} suppresses total power dissipation to $8.14$\,mW, a $8.4\times$ to $22\times$ reduction relative to these designs. The $52.63\,\mu$s runtime is determined analytically from the $5{,}263$ clock cycles at the 10\,ns constraint, whereas the time reported in~\cite{xchen2018} includes DDR transfers. After normalisation (Table~\ref{tab:power_comp}), the proposed core has the lowest normalised power of all designs ($\hat{P}=33.0$). It is worse on normalised area than~\cite{aspaul2014} and~\cite{alsuhli2025}, and worse on normalised energy than~\cite{xchen2018} and~\cite{alsuhli2025}, because it trades throughput for power. This supports sub-byte scaling as an effective strategy for fitting dense DSP acceleration within strict edge-computing power budgets.

Normalised metrics follow \cite{alsuhli2025}, defined as $\hat{A} = \frac{1000A}{n (L_m/22)^2 (W_L/64)}$, $\hat{P} = \frac{1000P}{n (V/0.72)^2 (W_L/64)}$, and $\hat{E} = \hat{P} \cdot t_E$, with $n=1024$ and baseline references of 22\,nm, 0.72\,V, and a 64-bit word, where $A$ is the area (mm$^2$), $P$ the power (mW), $t_E$ the execution time ($\mu$s), $L_m$ the technology node (nm), $V$ the supply voltage (V), and $W_L$ the word length in bits of one real value.

\normalsize
\section{Conclusion}
\textit{EvoFFT} redefines low-power FFT synthesis via closed-loop, stage-aware NSGA-II precision optimization. By assigning FP4 to early stages with small dynamic ranges and preserving FP8 for intermediate rotations, our folded hardware template achieves up to a $4.4\times$ area reduction on FPGA across transform sizes. On ASIC, the mixed core is $1.13\times$/$1.70\times$ smaller and consumes $1.12\text{--}1.48\times$/$2.10\text{--}2.75\times$ less energy per transform than uniform FP16/FP32 baselines. All design files and scripts are open-sourced at \cite{designfilesFPGA,designfilesASIC}.

\FloatBarrier
\balance

\end{document}